# Portfolio Selection Forecasts Are a Belle Art, Not Economics or Finance

Victor Olkhov

Independent, Moscow, Russia

victor.olkhov@gmail.com

ORCID: 0000-0003-0944-5113

## Abstract

We discuss three obstacles that forbid deriving economically justified forecasts of portfolio variance and risks and thus bar optimal portfolio selection. 1. We show that Markowitz’s variance describes the portfolios traded at the exchange only in the approximation of constant volumes of consecutive trades. We derive the market-based variance that accounts for random volumes of consecutive trades. 2. We show that the measure of risks that actual future returns and variances may deviate from their current forecasts depends on the predictions of up to $4^{th}$ statistical moments of values and volumes of successive trades with portfolio securities. 3. We explain that the assessments of these market risks depend on corresponding forecasts of up to the $4^{th}$ statistical moments of macroeconomic variables, which are almost absent. That essentially limits the econometric basis and theoretical economic rationale of the predictions of portfolio variance and market risks. Without econometrically and economically justified forecasts of market risks, optimal portfolio selection becomes more of an investment artwork of empirical anticipations and AI methods.

This research received no support, specific grant, or financial assistance from funding agencies in the public, commercial, or nonprofit sectors.

# 1. Introduction

The modern portfolio theory and optimal portfolio selection have their roots in the famous article by Markowitz (1952). Markowitz considered the forecast of the portfolio variance $\Theta_M(T,t_0)$ (A.1) at horizon $T$ as a measure of the market risks that future returns $R(t_i;t_0)$ may vary from the predicted return $R(T;t_0)$ (A.3). Markowitz’s optimal portfolio recipe with maximum predicted return under minimum predicted risks gave a start for numerous studies in portfolio theory and investment strategies that enriched his rather simple relations with additional factors and complications.

In particular, Merton (1969) described a lifetime portfolio with continuous time. Pogue (1970) extended the dependence of optimal portfolios on transaction costs, short sales, leverage policies, and taxes. Samuelson (1970) proposed to account for higher statistical moments of returns. That was developed later in numerous articles (Konno and Suzuki, 1995; Harvey et al., 2010; Beardsley, Field, and Xiao, 2012). Rubinstein (2002) and Boyd et al. (2024), at the $50^{th}$ and $70^{th}$ year retrospectives, highlighted the achievements of Markowitz’s (1952; 1991) portfolio theory.

However, after almost 75 years since Markowitz’s (1952) study, different investors choose different portfolios. The investment banks, hedge funds, and portfolio managers give different advice for portfolio selections. Is such a high plurality of “optimal” portfolios the result of different preferences, various time horizons, and variable risk aversions, or is there something else that generates such an endless diversity in portfolio selection?

We show that theoretically and empirically justified economic guidance for optimal portfolio selection that was proposed by Markowitz in 1952 and then has been repeatedly improved and advanced during the last 75 years meets the significant economic obstacles that hinder and preclude optimal portfolio selection. As the main obstacle, we consider the absence of theoretical economic models and empirical justifications of the market risk predictions. Without the empirical and theoretical validations of market risk predictions, the fortunate portfolio selection becomes more a mixture of investing artwork based on empirical luck and AI methods than the result of econometrics, economic, and financial theories.

To support our concerns, we restudy the case that was described by Markowitz (1952) and omit all further developments, complications, and enhancements proposed since 1952. We simplify the problem and consider the returns of securities that are determined only by the prices of trades made at the exchange. We don’t account for returns related to the dividend payoffs. We consider the random values and volumes of trades made at the exchange with the portfolio’s securities as the source of the randomness of prices and returns. The trades at the exchange are executed each working day, while dividend payoffs occur once a year. Such a great difference in the frequency of two random events forces one to consider their means and variances independently. The obvious dependence of prices on soon-expected dividends near the term of payoffs may be studied as a second approximation.

We show that accounting for the consecutive trades at the exchange with portfolio securities, even for this simple model, doesn’t let the investors econometrically and economically justify their forecasts of market risks. That ruins the hopes of creating a theoretical economic foundation that will validate the investment strategies and decisions, which lead to higher returns under lower risks. The thriving investors should consider their forecasts of market risks that lead them to high portfolio returns as a pleasant gift of their investing artwork but not as a deserved success of their calculations and predictions according to economic and portfolio theory. In modern finance, the successful portfolio selection should be flavored with a reasonable piece of the investing artwork, and this proportion to gain high returns is rather high.

We emphasize that our consideration of consecutive random trades made at the exchange with the portfolio’s securities has nothing in common with the hypotheses of perfect liquidity, frictionless markets, market depth, or other imaginable market specifications. We don’t model market microstructure or process high-frequency asset pricing. Indeed, successive trades at the exchange are made each tick. However, the investor may collect values and volumes of trades made during minutes, hours, days, or whatever, and study the time series of consecutive collective trades made with periods equal to minutes, hours, days, or whatever (see additional explanations after equation (A.5)). The periods between trades determine the duration of the averaging interval (A.5), which should contain a sufficient number, for example $N \sim 30\text{-}50$, trades for the reliable assessment of the first 4 statistical moments. The collective values and volumes of trades made during 1 min give $N \sim 60$ successive trades during an hour-long averaging interval, which is sufficient for the assessments of the first 4 statistical moments. The trades with collective values and volumes made during 10 min give $N \sim 50$ consecutive trades per 8-hour working day averaging interval. Each investor may select his duration of the period between consecutive trades and the corresponding averaging interval.

The main text of the article gives the qualitative argumentation of our study to practitioners and is completely free from math. In Section 2, we explain the origin of the limitation of applicability of Markowitz’s variance to describe the portfolios traded at the exchange only to the case of constant volumes of consecutive trades. Markowitz didn’t consider trades made at the exchange as source of securities’ random returns. He had treated securities’ returns as primitives and stated that the portfolio’s random returns equal the sum of random returns of securities weighted by the relative amounts invested in the securities. Markowitz’s variance is a direct consequence of his equation on the portfolio’s random returns. Markowitz gave no proof of the applicability of his equation and his variance to the description of the portfolios traded at the exchange. We show that the applicability of Markowitz’s variance is limited by the approximation of constant volumes of consecutive trades at the exchange.

To extend the use of Markowitz’s mean-variance frame to the case of random trade volumes, we derive a market-based equation that describes portfolio random returns as the sum of random returns of securities weighted by the relative amounts invested in the security and by relative random volumes of trades with securities. The last random factors were missed by Markowitz.

In Section 3, we derive that the risk measures that future returns and variances may deviate from their current forecasts depend on up to the $4^{th}$ statistical moments of the predictions of values and volumes of the consecutive trades. In Section 4, we explain the economic obstacles that hurdle econometric and theoretical economic justifications of the forecasts of these market risks. In Section 5 we propose practical recommendations. Conclusion in Section 6. All math derivations are collected in Appendices A and B for those who have the will and skills to study them. In App. A, we describe how the investor, who collected his portfolio at time $t_0$ in the past and since doesn’t trade shares of his portfolio, may observe the time series of trades made at the exchange with his securities and transform them in the time series of values and volumes, which model the trades with his portfolio as with a single security. This transformation permits the introduction of the random trade prices per share of the portfolio and the portfolio’s random gross returns in a generally accepted way, like for any tradable market security, as the ratio of the current and past prices. That helps derive a market-based equation that describes the dependence of the portfolio’s random returns on random returns of its securities and derive the dependence of market-based variance, which accounts for the effects of random trade volumes. In App. B, we introduce the measure of the risks that the future variance may deviate from its current forecasts. References to our papers may help those who want to better understand our results.

## 2. The origin of the limitations of Markowitz’s portfolio variance

Markowitz didn’t consider the trades made at the exchange with portfolio securities as the origin of the randomness of their returns. He treated returns as primitives and introduced the equation (A.4) on portfolio random returns (Markowitz, 1952, p. 81) as the sum of random returns of portfolio securities weighted by the relative amount invested in the security. This equation results in the expression of the canonical Markowitz’s variance $\Theta_M(t,t_0)$ (A.1).

However, investors compose their portfolios with securities that are traded at the exchange. We know no attempts to prove the applicability of the Markowitz equation (A.4) to the description of random returns of the portfolios traded at the exchange. The lack of such studies raises questions: Do the random returns of the portfolio traded at the exchange depend on random returns of its securities only, or may they depend also on some additional random variables, like random volumes of trades with portfolio securities? How accurately may Markowitz’s variance, which was derived without accounting for random trades at the exchange, describe the portfolios traded at the exchange under random trade volumes?

We respond to these questions. Like Markowitz, we consider the investor who at time $t_0$ in the past collected his portfolio of $j=1,..J$ securities and since doesn’t trade it. At the current time $t$ during an averaging interval (A.5), the investor observes the time series of values and volumes of consecutive trades with his securities made at the exchange. That permits him to model the current mean return and variance of his portfolio and may help to forecast them at horizon $T$.

The value $Q(t_0)$ and the number $W(t_0)$ of shares of all $J$ portfolio’s securities at time $t_0$ in the past determine the prices $s(t_0)$ per one share of the portfolio due to the trivial equation $Q(t_0)= s(t_0) W(t_0)$. We introduce the transformation (App. A.1 and A.2) that models the values $Q(t_i)$, volumes $W(t_i)$, and prices $s(t_i)$ of trades made at time $t_i$ with the portfolio as with a single security, and $Q(t_i)= s(t_i) W(t_i)$. That allows determining the portfolio’s random return $R(t_i;t_0)= s(t_i)/s(t_0)$ (A.17), like random returns $R_j(t_i;t_0)$ (A.6) of the portfolio’s securities traded at the exchange. The dependence of the values $Q(t_i)$ and volumes $W(t_i)$ of trades with the portfolio on the values and volumes of trades made at the exchange with its securities (A.12- A.14) determines the portfolio’s random returns $R(t_i;t_0)$ (A.20) as the sum of random returns $R_j(t_i;t_0)$ of its securities weighted by the relative amounts $X_j(t_0)$ (A.21) invested in the securities at time $t_0$ and on relative random volumes of trades $x_j(t_i)/x_j(t_0)$ (A.18- A.21) with securities at time $t_i$. Markowitz didn’t consider the trades at the exchange as the source of the portfolio’s random returns, and his equation (A.4) doesn’t account for the relative random volumes of trades $x_j(t_i)/x_j(t_0)$ with securities. We show that when all trade volumes with securities at the exchange are constant, the relative random volumes of trades $x_j(t_i)/x_j(t_0) = 1$ with securities equal to one, and the equation (A.20) is reduced to Markowitz’s equation (A.4) on portfolio random returns. That proves that Markowitz’s variance $\Theta_M(t,t_0)$ (A.1), which is a consequence of his equation (A.4), describes the portfolios traded at the exchange only in a limited case when all trade volumes with securities are constant.

To enlarge the applicability of Markowitz’s mean-variance frame, we derive the market-based variance that accounts for random volumes of consecutive trades with portfolio securities.

Actually, the choice of the approximations of random trade volumes or constant trade volumes determines the different statistics of prices and returns, as well as different expressions of the variances of each security and of the portfolio composed of many securities (Olkhov, 2022; 2023a; 2025a; 2026). To decide what approximation to select, the investor at the current time $t$ may measure the coefficients of variation (A.26) of volumes of consecutive trades with the portfolio’s securities and with the portfolio as a whole. All practitioners, for many years, used the coefficient of variation under a different name.

Since Sharpe (1966) introduced his Sharpe Ratio, which is reciprocal of the coefficient of variation of returns, all investors know and use it. We consider the coefficient of variation of trade volumes as a measure of their randomness during the averaging interval. The assessments of the current coefficients of variation of trade volumes and their forecasts at horizon $T$ determine how the investor should estimate the means and variances of his securities and of the portfolio.

In section A3 of App. A, we show that if the coefficient of variation of portfolio trade volumes (A.26) is near zero, one may use the approximation of constant trade volumes and Markowitz’s variance $\Theta_M(t,t_0)$ (A.1) or the Taylor series of the market-based variance $\Theta(t,t_0)$ by the coefficient of variation of trade volumes, taking Markowitz’s variance $\Theta_M(t,t_0)$ as a zero approximation (Olkhov, 2025b). However, if the coefficient of variation of trade volumes is large, the use of constant trade volume approximation will give wrong assessments, and the investor should use market-based variance $\Theta(t,t_0)$ (A.28).

The simplicity of Markowitz’s (1952) variance $\Theta_M(t,t_0)$ gave a start for the development of modern portfolio theory and the importance of his results cannot be overemphasized.

However, to be market-successful, the investors should more accurately account for the impact of random trade volumes in the real market. Practitioners should recall that, in some sense, the use of constant trade volume approximation while predicting variances, which depend on random trade volumes, is like the use of constant steps while forecasting random Brownian walks. A little hope to get correct results.

Ultimately, the practitioners should account for the use of two basic market approximations. The use of constant trade volumes is simpler and cheaper. To estimate the risk the at horizon $T$ future returns may deviate from their forecasts, the practitioners should predict the portfolio variance. Keep in mind that the forecasts under the constant trade volume approximations may be rather inaccurate and result in losses. The forecasts that account for random trade volumes require more skills, efforts, data, and expenses but open the way for more reliable predictions of portfolio returns. Each may make his own choice.

## 3. Forecasts of variance and variance-of-variance as measures of two market risks

In 1952 Markowitz highlighted that the random nature of returns may cause the future returns to deviate from their current forecasts and proposed the predictions of variance as the measure of such risks. The number of studies that model and forecast variance or volatility is almost infinite, and the references (Poon and Granger, 2003; Figlewski, 2004; Andersen et al., 2005) and references therein give only a tiny piece of this subject. Mainly the volatility studies describe the option pricing models, advanced derivatives, and new trading instruments at the exchanges. The development of stochastic volatility models of option pricing (Hull and White, 1987; Wiggins, 1987) and many others, results in studies of variance of variance (Engle and Ishida, 2002) and volatility of volatility (Whaley, 1993; Ingber and Wilson, 1999; Whaley, 2009; Park, 2013; Huang et al., 2018). In 1993 Whaley introduced VIX, and this Volatility Index is used by Cboe as a measure of the “*market’s expectation of 30-day forward-looking volatility of the U.S. equity market, as conveyed by S&P 500 Index option prices*.” (Cboe, 2026).

In some sense all these studies follow Samuelson (1970), who has accounted for all higher statistical moments for portfolio selection. Since his work, many researchers have used skewness and kurtosis, the $3^{rd}$ and $4^{th}$ central statistical moments of returns, to extend models for optimal portfolio selection (Kraus and Litzenberger, 1976; Konno and Suzuki, 1995; Das and Sundaram, 1997; Chacko and Viceira, 1999; Liu, 2006; Beardsley, Field, and Xiao, 2012; Uberti, 2023).

We discuss the problems that are similar to stochastic models of volatility-of-volatility in option pricing and kurtosis in portfolio selection and consider the measures of risks that future returns and their variances may deviate from their forecasts. Such deviations highlight the uncertainty of market risk predictions. However, we put the main focus of our study on the dependence of these market risks’ measures on the forecasts of the statistical moments of values and volumes of trades made at the exchange with the portfolio securities.

Markowitz (1952) proposed the forecast of the variance as a measure of risk that future returns may deviate from their predictions. In App. A, we derive that market-based variance $\Theta(t,t_0)$ (A.27; A.28) depends on the means and covariances of values and volumes (A.14) of consecutive trades that model the trade with the portfolio as with a single security.

It is rather evident that future variance may deviate from its forecasts, like future returns may deviate from returns’ predictions. The deviation of the future variance from current forecasts may cause unexpected additional losses due to the possible decline of portfolio returns below the level that was determined by the current forecast of the variance. We consider the predictions of the portfolio’s variance-of-variance at horizon $T$ as a measure of risks that the future variance may deviate from its current forecast and in App. B derive that this measure depends on the predictions at horizon $T$ of up to the $4^{th}$ statistical moments of the values and volumes of trades with the portfolio’s securities that would be made during the future averaging interval.

Ultimately, to assess the market risks that future returns and variance may deviate from their forecasts, the investor should predict the variance and the variance-of-variance. It is obvious that possible deviations of future variance-of-variance from its current forecasts define next market risks that may also impact optimal portfolios, but we neglect them at this stage.

The main thing that is needed for the practitioners to make a selection of an optimal portfolio is reliable, accurate, and economically justified predictions of two market risks, which determine the core of the selection problem. However, the reliability of any such predictions is more than uncertain.

The complexity and insecurity of econometric and theoretical economic justifications of the forecasts of the variance $\Theta(t,t_0)$ (A.28) and variance-of-variance have the origin in their dependence on the predictions of up to the $4^{th}$ statistical moments of time series of values and volumes of trades made at the exchange with the portfolio’s securities during the future averaging interval at horizon $T$. These are the main economic hurdles that determine theoretical irremovable inaccuracy of market risks predictions.

In the next section we discuss the econometric and theoretical economic factors that make the forecasts of statistical moments of predicted time series of trades with securities during future averaging intervals almost impossible. Practitioners have to accept that probably 90% of their investment success and the great selection of the optimal portfolio as a result of their wise predictions of market risks may be thanks to their market fortunes and empirical foresights rather than the processing of econometric data under the laws of economics and finance.

## 4. What limits the predicting capacities of economic theories?

We consider the values and volumes of economic and financial trades made in the economy as the source of changes of macroeconomic variables during a macroeconomic period $\Delta_M$, which can be equal to weeks, months, quarters, etc. We account for all transactions in the economy, trades at exchanges, OTC deals, bank operations, retail and service deals, trades with goods, commodities, etc., that were made in the economy during the period $\Delta_M$. The changes of macroeconomic variables during $\Delta_M$ are determined by the sums of values or volumes of specific transactions made in the economy or by their linear forms (Fox et al., 2024). For example, one may consider macroeconomic investment as the sum of the values of all investment deals made in the economy during $\Delta_M$, macroeconomic credits as the sum of the values of all credits issued in the economy, GDP as the sum of the value added of all trades made in the economy plus the balance of export-import deals (Fox et al., 2024), etc. The sum of $N$ terms of random time series of values or volumes of trades made during the macroeconomic period $\Delta_M$ has meaning of an average. Simply speaking, macroeconomic variables are the means or linear forms of means of values or volumes of corresponding trades, transactions, and deals made in the economy during $\Delta_M$ (Olkhov, 2023b). The assessments of macroeconomic variables may be direct, based on the observed time series of values and volumes of trades made in the economy during $\Delta_M$, or indirect, based on other econometric observations (Fox et al., 2024). The uncertainties of the predictions of macroeconomic variables, as the forecasts of the means of random variables, are measured by the forecasts of their variances. It is almost the same as Markowitz’s idea that the forecast of variance is a measure of the uncertainty of return’s predictions.

However, econometrics observes and describes only a tiny fraction of variances of prices and returns of markets, economic sectors, or industries. Modern econometrics doesn’t observe the variances of most macroeconomic variables, like investment, credits, GDP, etc. The lack of the observed data required for the assessment of the current variances of macroeconomic variables makes their predictions almost senseless. The variance is the $2^{nd}$ central statistical moment, and the absence or high uncertainty of its forecasts causes the accuracy of the predictions of most macroeconomic variables as the means of corresponding trade time series to be less than the accuracy of Gaussian distributions, which are determined by two statistical moments, although the probabilities of macroeconomic variables are non-Gaussian.

The forecasts of the variance-of-variance as a measure of risks of deviations of future variance from their predictions, require systematic observations, modeling, and predictions of up to the $4^{th}$ statistical moments of the values and volumes of consecutive trades with the portfolio, which, in their turn, depend on the forecasts of up to $4^{th}$ statistical moments and covariances of values and volumes of consecutive trades in the economy, which are absent and not even discussed. The econometric observations and modeling of the highest statistical moments of trades are all the more absent.

Meanwhile, the observations, assessments, and predictions of statistical moments of trades are the only way to forecast their probability distributions. The more statistical moments of trade values and volumes are observed and predicted, the more accurate will be the description and forecasts of their probability distributions (Shiryaev, 1999; Shreve, 2004). The processing of the past and current statistical moments of trade values and volumes gives the option for predicting them at horizon $T$. However, the predictions of the time series of values and volumes of trades in the economy depend on the forecasts of the macroeconomic environment and macroeconomic variables, which, in their turn, are determined by the predictions of statistical moments of trade values and volumes. This reveals completely nontrivial strong random feedback in the economy, which is not described by current econometrics and theoretical economics.

Among other things, these obstacles and limitations are multiplied by the unintended use by default of the approximations of constant trade volumes, which is helpless while forecasting the variables, which depend on random trade volumes. In particular, we consider the unintended use of constant trade volume approximation as one of the main causes of the low accuracy and reliability of returns forecasts declared by many studies (Kandel and Stambaugh, 1995; Campbell and Yogo, 2003; Golez and Koudijs, 2017). The econometric and theoretical economic justifications of the predictions of market risks as the forecasts of variance-of-variance, which depend on the $4^{th}$ statistical moments of values and volumes of trades, are absent. For many years that will limit any efforts for the economic justifications of return’s forecasts.

The high demand for predictions of market prices and returns in the absence of econometric and theoretical justification of these forecasts opens a wide field for the rise of forecast artworks, wise empirical anticipations, and AI methods. Practitioners should accept that their investment strategies and optimal portfolio selection decisions are guided by a tiny fraction of economic theory and a large share of the investing art.

## 5. Recommendations for practitioners

We propose recommendations that result from our discussion.

1. The investors could use the transformation that converts the time series of values and volumes of trades made at the exchange with the numerous portfolio’s securities into the time series of values and volumes that model the trades with the portfolio as with a single security. This transformation determines the random prices per share and returns of trades made at the exchange with the portfolio in the same form as market trades determine random prices and returns of any tradable security. That establishes an equal description of the means and variances of any security and the portfolio composed of many securities. The iteration procedures may help the investors to compose portfolios of portfolios, etc.

2. The use of the time series of prices only or returns only for modeling and forecasting the means and variances of a security or portfolio implicitly but certainly reveals that practitioners accept and follow a limited approximation of constant trade volumes. This is simpler than the market-based approximation but may mislead the investors, just as the use of constant steps may mislead the forecasts of Brownian walks. The use of market-based description that accounts for the effects of random trade volumes is more complex and requires more data, skills, and expenses. That should be beneficial for BlackRock’s Aladdin and similar users, but maybe too complex for small personal investors. We recommend the practitioners calculate the coefficients of variation of the current time series of trade volumes to check up on their current rate of randomness. If the coefficients of variation of the volumes of trades with the portfolio’s securities and trade volumes with the portfolio are small enough, one may use the approximation of constant trade volumes. If the coefficient of variation of the volumes of trades with the portfolio during the current averaging interval is rather large, the investors may use the Taylor series of the portfolio variance or its market-based expression or consider the decomposition of the portfolio variance $\Theta(t,t_0)$ by its $j=1,..J$ securities (Olkhov, 2025a; 2025b; 2026).

3. The selection between the market-based or constant trade volume approximations determines the form of the statistics of prices and returns (Olkhov, 2022; 2023a), the expressions of means and variances, and may result in the derivation of different forecasts. To make a forecast at horizon $T$, practitioners should predict the coefficient of variation of trade volumes and choose the approximation of constant or random trade volumes according to their forecast.

4. The selection of the market-based or constant trade volume approximations determines different expressions and the values of the portfolio variance. The coefficient of variation of trade volumes also impacts the portfolio’s Sharpe Ratio. The practitioners may adjust their assessments of the Sharpe Ratio to one that accounts for the impact of random trade volumes (Olkhov, 2026). We recall that the Sharpe Ratio is the reciprocal of the coefficient of variation of portfolio returns.

5. The practitioners should account for that no empirical validation, evidence, or simulation may prove or rebut the advantages or flaws of market-based variance with respect to Markowitz’ variance. Empirical data may validate only measurable variables or their sums, like investments, credits, consumption, etc. Variance is a $2^{nd}$ central statistical moment, and it is not empirically measured but is calculated according to a particular probability model that describes portfolios traded at the exchange. Variance can’t be empirically validated or rejected. Only theory may provide to investors the economic justifications for the selection between two definitions of variance and two assessments of market risks. ”There is nothing more practical than a good theory” – a statement attributed to great physicists James Clerk Maxwell or Ludwig Boltzmann. Probably, practitioners may think that it is much more profitable and secure to go with the flow and keep using the familiar Markowitz’s variance as the investment majority did for the last 75 years, regardless of the fact that it doesn’t account for the impact of random trade volumes. Each should think for himself and make his own decision.

## 6. Conclusion

We consider the simplest portfolio selection when returns are determined only by the results of trades made at the exchange with securities and don’t account for the dividend payoffs. Below we present the main results of our paper.

1. We consider the portfolios that are traded at the exchange and derive the transformation that converts the time series of values and volumes of consecutive trades made at the exchange with numerous portfolio securities $j=1,2,..J$ into the time series of values and volumes that model the trade with the portfolio as with a single security. That allows defining random prices per share of the portfolio and portfolio’s random returns of trades made at time $t_i$ like how one defines random prices and returns of trades with any security. That results in the equation (A.20) that describes portfolio random returns of trades made at time $t_i$ as a sum of random returns at time $t_i$ of its securities weighted by the relative amounts invested in this security at time $t_0$ and by the relative random volumes of trades at time $t_i$ with securities. The last term was not accounted for by Markowitz’s equation (A.4), as he didn’t consider the trades with portfolio’s securities at the exchange as the origin of random returns.

2. We show that in the approximation when all trade volumes with securities are constant, the equation (A.20) is reduced to Markowitz’s (1952) equation (A.4). That proves that Markowitz’s (1952) variance $\Theta_M(t,t_0)$ (A.1), which is a direct consequence of (A.4), describes the portfolio variance only in a limited case of constant trade volumes. The use of Markowitz’s variance $\Theta_M(t,t_0)$ while predicting the variance of the portfolio traded at the exchange and having random trade volumes is just like the use of constant steps while predicting random Brownian walks.

3. The consideration of the portfolios traded at the exchange and the use of the proposed transformation allow us to derive the portfolio market-based variance $\Theta(t,t_0)$ (A.27; A.28) that accounts for the impact of random volumes of consecutive trades with securities. The use of variance $\Theta(t,t_0)$ broadens the implementation of Markowitz’s *mean-variance theory* to the case of portfolios traded at the exchange under random trade volumes with portfolio securities.

4. We derived the Taylor series of the market-based variance $\Theta(t,t_0)$ (A.27; A.28) up to the $2^{nd}$ power by the coefficients of variations $\chi^2$ of random trade volumes, taking Markowitz’s variance $\Theta_M(t,t_0)$ (A.1) as a zero approximation when $\chi=0$.

5. We emphasize that the Sharpe Ratio is the reciprocal of the coefficient of variation of portfolio returns. We derive the expression of a market-based Sharpe Ratio that accounts for the random trade volumes. We derive the Taylor series of the Sharpe Ratio up to the $2^{nd}$ power of the coefficient of variation $\chi^2$ of random trade volumes.

6. We consider market risks that future variance at horizon $T$ may deviate from its current predictions, just like future returns may deviate from their current forecasts. We define the measure of these risks as a forecast of the variance-of-variance and obtain its dependence on up to the $4^{th}$ statistical moments of values and volumes of market trades at the exchange and their covariances. These risks, in some sense, is like stochastic volatility models of option pricing (Whaley, 1993; Engle and Ishida, 2002; Whaley, 2009; Park, 2013; Huang et al., 2018).

7. To estimate market risks of possible deviations of future returns and variances from their forecasts, practitioners should have reliable forecasts of the market-based variance and variance-of-variance. We show that their predictions at horizon $T$ depend on the forecasts of up to the $4^{th}$ statistical moments of the time series of values and volumes of trades that will be made at the exchange with securities during the future averaging interval. However, modern theoretical economics has no econometric data to model or justify these forecasts.

Without the econometric basis and economic justifications of market risk predictions, the high demand for forecasting the means and variances of returns to select the optimal portfolio for years to come will be covered mainly by a mixture of investment artwork, empirical anticipations, and AI rather than by the methods of econometrics, economics, and financial theory.

## Appendix A.

## Markowitz’s variance describes only a limited case of constant trade volumes

We consider the portfolio that was collected by the investor at time $t_0$ in the past of $j=1,..J$ securities and since remains unchanged. The investor observes the trades made with his securities at the exchange and models portfolio mean return and variance. This Appendix presents three results.

***A.1.*** We show how one may transform the time series of values $C_j(t_i)$ and volumes $U_j(t_i)$ (A.6) of consecutive trades with portfolio securities $j$, $j=1,2,..J$, made at the exchange during the current averaging interval $\Delta$ (A.5) and obtain the time series of values $Q(t_i)$ and volumes $W(t_i)$ (A.14) that model consecutive trades with the portfolio as with a single security and determine portfolio random prices and returns in the same form as trades at the exchange determine random prices and returns of any security.

***A.2.*** Markovitz determined the equation (A.4) that describes the portfolio random returns as a sum of random returns of its securities weighted by the relative amounts invested into these securities. Markowitz didn’t consider the trades made at the exchange with securities as an origin of the randomness of their returns. He gave the only comments to justify the equation (A.4): *“The return (R) of the portfolio as a whole is a weighted sum of random variables (where the investor may choose the weights).”* (Markowitz, 1952, p. 81). That raises questions of the applicability of Markowitz’s equation (A.4) and his canonical variance (A.1), which is a direct consequence of (A.4), for the description of portfolios composed of securities that are traded at the exchanges.

We show that the use of Markowitz’s equation (A.4) for modeling random returns of the portfolio traded at the exchange is limited by a case of constant trade volumes. To do that, we show that the time series of values $Q(t_i)$ and volumes $W(t_i)$ (A.14), which models the trades with the portfolio, as with a single security, define random prices per share of the portfolio and random returns of the portfolio in the same form as trades at the exchange determine random prices and returns of any single security. The dependence of values $Q(t_i)$ and volumes $W(t_i)$ (A.14), which models the trades with the portfolio on the values and volumes of trades with portfolio’s securities, defines the market-based equation (A.20) on random portfolio returns as the sum of random returns of securities weighted by the relative amounts invested into securities and by relative random volumes of trades with securities. This last random variable, relative random volumes of trades with securities, is not accounted for by the equation (A.4) proposed by Markowitz (1952). If all volumes of consecutive trades with securities are constant, the relative random volumes of trades with securities equal a unit, and the equation on random portfolio returns (A.20) is reduced to Markowitz’s equation (A.4). That proves that Markowitz’s equation (A.4) and the portfolio variance $\Theta_M(t,t_0)$ (A.1), which is a consequence of (A.4), describe only a case of constant trade volumes. This is not the revision of the model described by Marowitz. It is the clarification of its applicability to the description of the portfolios traded at the exchanges.

***A.3.*** We use the time series of values $Q(t_i)$ and volumes $W(t_i)$ (A.14), which models the trades with the portfolio, and derive the dependence of market-based portfolio variance $\Theta(t,t_0)$ (A.28) on covariances of values $Q(t_i)$ and volumes $W(t_i)$ of consecutive trades with the portfolio during $\Delta$ (A.5). The decomposition of the market-based portfolio variance $\Theta(t,t_0)$ by the covariances of its securities $j=1,2,..J$ is described in Olkhov (2025a; 2025b). This result extends the use of Markowitz’s mean-variance frame to the case of portfolios traded at the exchange with random trade volumes. If all volumes $U_j(t_i)$ of consecutive trades with securities are constant during $\Delta$, the market-based variance $\Theta(t,t_0)$ (A.28) coincides with Markowitz’s variance $\Theta_M(t,t_0)$ (A.1).

### ***A.1. Trades with portfolio as with a single security***

We follow Markowitz (1952) and consider the investor who collected his portfolio at time $t_0$ in the past with shares of $j=1,..J$ securities and since doesn’t trade shares of his portfolio. Markowitz (1952) derived the expression of portfolio variance $\Theta_M(t,t_0)$ at time $t$ in the form:

$$\Theta_M(t,t_0) = \sum_{j,k=1}^{J} \theta_{jk}(t,t_0) X_j(t_0)\, X_k(t_0) \tag{A.1}$$

The coefficients $\theta_{jk}(t,t_0)$ (A.2) denote the covariance of the random returns $R_j(t_i;t_0)$ of securities $j$ and $k$, and $X_j(t_0)$ denotes relative amounts invested into security $j$ at time $t_0$ in the past.

$$\theta_{jk}(t,t_0) = E\left[(R_j(t_i,t_0) - R_j(t,t_0)) \cdot (R_k(t_i,t_0) - R_k(t,t_0))\right] \tag{A.2}$$

$E[..]$ denotes mathematical expectation, and $R_j(t;t_0)$ denotes mean return of security $j$ at time $t$. Markowitz derived the mean return $R(t,t_0)$ (A.3) of the portfolio as:

$$R(t,t_0) = \sum_{j=1}^{J} R_j(t,t_0)\, X_j(t_0) \tag{A.3}$$

Markowitz (1952) introduced the equation (A.4) that describes the dependence of random returns $R(t_i;t_0)$ of the portfolio as a sum of random returns $R_j(t_i;t_0)$ of its securities weighted by the relative amounts $X_j(t_0)$ invested into security at time $t_0$ in the past:

$$R(t_i,t_0) = \sum_{j=1}^{J} R_j(t_i,t_0)\, X_j(t_0) \tag{A.4}$$

The mean return $R(t,t_0)$ (A.3) and variance $\Theta_M(t,t_0)$ (A.1) are direct consequences of (A.4).

Markowitz derived his equation (A.4) without considering random trades at the exchange as the origin of the randomness of the portfolio and securities returns. Meanwhile, the investors trade the securities of their portfolios at the exchange, and the trade records of the deals made at the exchange give random time series of prices and returns of securities. That raises the questions of the applicability of Markowitz’s equation (A.4) to the description of random returns of the portfolio traded at the exchange. To clarify the applicability of Markowitz’s equation (A.4) to the description of portfolios traded at the exchange, we derive the equation (A.20) that accounts for random values of volumes of consecutive trades made at the exchange with portfolio securities. To do that we consider the investor who wants to model the current mean return and variance of his portfolio.

During an averaging interval $\Delta$ (A.5), the investor may observe the time series of values $C_j(t_i)$ and volumes $U_j(t_i)$ of consecutive trades made at the exchange with the shares of his portfolio.

$$\Delta = \left[ t - \frac{\Delta}{2}; \; t + \frac{\Delta}{2} \right] \quad ; \quad t_i \in \Delta \quad ; \quad i = 1, \dots N \quad ; \quad N \cdot \varepsilon = \Delta \quad ; \quad N \gg 1 \tag{A.5}$$

We assume that the time period $\varepsilon$ between trades at time $t_i$ and $t_{i+1}=t_i+\varepsilon$ is a constant and the same for the trades with all $j=1,..J$ securities of the portfolio. The minimum period $\varepsilon$ between trades equals the tick. However, the investors may consider the sums of the values $C_j(t_i)$ and volumes $U_j(t_i)$ of all trades made at the exchange during any reasonable period that may be equal to minutes, hours, days, or whatever and avoid the use of the tick-trade time series of high frequency. The averaging interval $\Delta$ (A.5) should contain a sufficient number $N \sim 30\text{-}50$ of consecutive collective trades for the reliable assessments of at least the first four statistical moments and covariances of trade values and volumes. If the portfolio managers are assessing the means and variances during the averaging interval $\Delta$ that equals an hour, they should collect trades made at the exchange during $\varepsilon \sim 1\ min$ to obtain $N \sim 60$ successive trades. If investors are assessing variance averaged during a trading day (~ 6-8 hours), they could collect trades during $\varepsilon \sim 5\text{-}10\ min$ to obtain $N \sim 40\text{-}100$ consecutive trades during $\Delta$. Ultimately, the practitioners should select the periods $\varepsilon \cdot N \sim \Delta$, according to their goals, and the use of high-frequency trade time series is almost never required.

The random values $C_j(t_i)$ and volumes $U_j(t_i)$ of trades with security $j$ at time $t_i$ during $\Delta$ (A.5) define random prices $p_j(t_i)$ (A.6) and random gross returns $R_j(t_i,t_0)$ (A.6) with respect to prices $p_j(t_0)$ of security $j$ in the past at time $t_0$:

$$C_j(t_i) = p_j(t_i) \cdot U_j(t_i) \quad ; \quad R_j(t_i, t_0) = \frac{p_j(t_i)}{p_j(t_0)} \tag{A.6}$$

Let us assume that at time $t_0$ in the past the portfolio had $U_j(t_0)$ shares of each security $j$, $j=1,..J$, of the value $C_j(t_0)$ and price $p_j(t_0)$ that obey the trivial equation (A.7):

$$C_j(t_0) = p_j(t_0) \cdot U_j(t_0) \quad ; \quad j = 1,..J \tag{A.7}$$

The total value $Q(t_0)$ and total number $W(t_0)$ of shares in the portfolio at time $t_0$ equal to:

$$Q(t_0) = \sum_{j=1}^{J} C_j(t_0) \quad ; \quad W(t_0) = \sum_{j=1}^{J} U_j(t_0) \quad ; \quad Q(t_0) = s(t_0)W(t_0) \tag{A.8}$$

The equation (A.8) defines the price $s(t_0)$ per share of the portfolio, which was composed of $j=1,..J$ securities at time $t_0$ in the past. This portfolio is determined by the number of shares $U_j(t_0)$ of each security $j$ and by the total number of shares $W(t_0)$ (A.8).

Below we show how one may transform the time series of values $C_j(t_i)$ and volumes $U_j(t_i)$ of consecutive trades with all portfolio securities $j=1,..J$ made at the exchange during averaging interval $\Delta$ (A.5) and obtain the time series of values $Q(t_i)$ and volumes $W(t_i)$ (A.14) that model the trades with the portfolio as with a single security. We recall that the investor doesn’t trade shares of his portfolio but only observes current trades at the exchange and uses them to model the current mean price, return, and variance of his portfolio.

The time series of values $Q(t_i)$ and volumes $W(t_i)$ (A.14) that model the trades made at the exchange with the portfolio at time $t_i$ determine random prices per share $s(t_i)$ (A.14) and portfolio’s random returns $R(t_i,t_0)=s(t_i)/s(t_0)$ (A.17) at time $t_i$ in the same way as values $C_j(t_i)$ and volumes $U_j(t_i)$ (A.6) of trades at time $t_i$ with securities $j=1,..J$ determine their random prices $p_j(t_i)$ and random returns $R_j(t_i,t_0)$ (A.6).

The dependence of values $Q(t_i)$, volumes $W(t_i)$, and prices per share $s(t_i)$ (A.14) of trades with the portfolio on the time series of values $C_j(t_i)$, volumes $U_j(t_i)$, and prices $p_j(t_i)$ (A.6) of trades made at time $t_i$ with the portfolio’s securities $j=1,..J$ determines the market-based equation (A.20) that describes the dependence of a portfolio’s random returns $R(t_i,t_0)$ on random returns $R_j(t_i,t_0)$ of its securities. The equation (A.20) is a consequence of the relations between time series of trades made at the exchange with the portfolio securities.

As we show below, if all volumes $U_j(t_i)$ of consecutive trades with portfolio securities at the exchange during the averaging interval are assumed constant during $\Delta$ (A.5) and $U_j(t_i)=U_j$, the market-based equation (A.20) is reduced to Markowitz’s equation (A.4). That proves that Markowitz’s equation (A.4) and the variance $\Theta_M(t,t_0)$ (A.1), which is the consequence of (A.4), describe portfolios traded at the exchange only in the limited case of constant trade volumes.

The time series of values $C_j(t_i)$ and volumes $U_j(t_i)$ of trades with his securities made during $\Delta$ determine the *n-th* statistical moments $C(t;n)$ (A.9) of values and volumes $U(t;n)$ (A.10). The functions $C_{\Sigma j}(t;n)$ (A.9) and $U_{\Sigma j}(t;n)$ (A.10) define the sums of their *n-th* power.

$$C_j(t;n) = E[{C_j}^n(t_i)] = \frac{1}{N}\sum_{i=1}^{N} {C_j}^n(t_i) \quad ; \quad C_{\Sigma j}(t;n) = \sum_{i=1}^{N} {C_j}^n(t_i) \qquad \text{(A.9)}$$

$$U_j(t;n) = E[{U_j}^n(t_i)] = \frac{1}{N}\sum_{i=1}^{N} {U_j}^n(t_i) \quad ; \quad U_{\Sigma j}(t;n) = \sum_{i=1}^{N} {U_j}^n(t_i) \qquad \text{(A.10)}$$

For $n=1$, the mean value $C(t;1)$ (A.9) and volume $U(t;1)$ (A.10) define the mean price $p_j(t;1)$ (A.11) of the trades with shares of security $j$ at time $t$ during $\Delta$ (A.5), which has a well-known form of volume weighted average price (VWAP) (Berkowitz et al., 1988):

$$p_j(t;1) = \frac{1}{U_{\Sigma j}(t;1)} \sum_{i=1}^{N} p_j(t_i)\, U_j(t_i) = \frac{C_j(t;1)}{U_j(t;1)} = \frac{C_{\Sigma j}(t;1)}{U_{\Sigma j}(t;1)} \qquad \text{(A.11)}$$

To guarantee the accuracy and reliability of statistical assessments, we assume that the investor should select such a duration of the averaging interval $\Delta$ (A.5) during which the total volume of trades $U_{\Sigma j}(t;1)$ (A.10) with each security $j=1,2,..J$ is much more than the number of shares $U_j(t_0)$ of this security in the portfolio. Hence, the number of shares $U_j(t_0)$ of each security $j$ was sold many times during $\Delta$ (A.5). That guarantees reliable statistical assessments of the means and variances of each security $j$ during $\Delta$ (A.5). $C_{\Sigma j}(t;1)$ (A.10) denotes the total value of trades with security $j=1,2,..J$ during $\Delta$ (A.5).

Let us explain the idea for modeling trades with the portfolio, as with a single security. At first, one may transform the time series of values $C_j(t_i)$ and volumes $U_j(t_i)$ (A.6) of consecutive trades made during $\Delta$ (A.5) with security $j$ and obtain the time series of values $c_j(t_i)$ and volumes $u_j(t_i)$ (A.12) that model the trade with the exact number of $U_j(t_0)$ shares of security $j$ in the portfolio, which were collected by the investor at time $t_0$ in the past. Then, at time $t_i$, the investor may sum the values $c_j(t_i)$ and volumes $u_j(t_i)$ (A.12) of all securities $j=1,2,..J$ and obtain the resulting values $Q(t_i)$ and volumes $W(t_i)$ that model the trade at time $t_i$ with the portfolio as with a single security.

Indeed, as we show below, the sum of the total trade volumes $W(t_i)$ with the portfolio during $\Delta$ (A.5) will be exactly equal to the total number $W(t_0)$ (A.8) of all shares in the portfolio. For each security $j$, the sum of total trade volumes $u_j(t_i)$ during $\Delta$ (A.5) will be exactly equal to the number of $U_j(t_0)$ shares of security $j$ in the portfolio. Thus, the resulting time series of values $Q(t_i)$ and volumes $W(t_i)$ model the trade with the portfolio during $\Delta$ (A.5). The initial assumption that the total trade volume $U_{\Sigma j}(t;1)$ (A.10) during $\Delta$ (A.5)with each security $j$ at the exchange at the current time $t$ is much more than the number of $U_j(t_0)$ shares of security $j$ in the portfolio guarantees the correctness and accuracy of the resulted statistics.

To implement the above logic, let us multiply each value $C_j(t_i)$ and volume $U_j(t_i)$ of trades with security $j$ by the ratio of the number of shares $U_j(t_0)$ of security $j$ in the portfolio at time $t_0$ to the current total volume $U_{\Sigma j}(t;1)$ (A.10) of trades at the exchange with security $j$ during $\Delta$. We obtain the adjusted values $c_j(t_i)$ and volumes $u_j(t_i)$:

$$c_j(t_i) = \frac{U_{\mathrm{j}}(t_0)}{U_{\Sigma \mathrm{j}}(t;1)} \cdot C_j(t_i) \quad ; \quad u_j(t_i) = \frac{U_{\mathrm{j}}(t_0)}{U_{\Sigma \mathrm{j}}(t;1)} \cdot U_j(t_i) \quad ; \quad c_j(t_i) = p_j(t_i) \cdot u_j(t_i) \quad \text{(A.12)}$$

The adjusted values $c_j(t_i)$ and volumes $u_j(t_i)$ (A.12) at time $t_i$ define the same prices $p_j(t_i)$ (A.12) of security $j$ as the values $C_j(t_i)$ and volumes $U_j(t_i)$ (A.6). The ratio $U_j(t_0)/U_{\Sigma j}(t;1)$ defines the fraction of shares of security $j$ in the portfolio in the total number of shares $U_{\Sigma j}(t;1)$ (A.7) traded at the current time $t$ with security $j$ at the exchange during $\Delta$ (A.5). For each security $j=1,..J$ in the portfolio, the adjusted values $c_j(t_i)$ and volumes $u_j(t_i)$ (A.12) model the trades at the exchange during $\Delta$ with the total volume $u_{\Sigma j}(t)$ (A.13), which is exactly equal to the number $U_j(t_0)$ of shares of security $j$ in the portfolio at time $t_0$ in the past:

$$u_{\Sigma j}(t) = \sum_{i=1}^{N} u_j(t_i) = \frac{U_j(t_0)}{U_{\Sigma j}(t;1)} \sum_{i=1}^{N} U_j(t_i) = \frac{U_j(t_0)}{U_{\Sigma j}(t;1)} U_{\Sigma j}(t;1) = U_j(t_0) \quad \text{(A.13)}$$

Let us sum the values $c_j(t_i)$ and volumes $u_j(t_i)$ of all securities $j=1,2,..J$ at time $t_i$ and define the time series of values $Q(t_i)$ and volumes $W(t_i)$ (A.14), which model the consecutive trades at time $t_i$ with the portfolio as with a single security:

$$Q(t_i) = \sum_{j=1}^{J} c_j(t_i) \quad ; \quad W(t_i) = \sum_{j=1}^{J} u_j(t_i) \quad ; \quad Q(t_i) = s(t_i) \cdot W(t_i) \quad \text{(A.14)}$$

The equation (A.14) models the trades at price $s(t_i)$ per share of the portfolio at time $t_i$. At the current time $t$, the total trade volume $W_\Sigma(t;1)$ (A.15) during $\Delta$ (A.5) equals the total number $W(t_0)$ (A.8) of shares in the portfolio at time $t_0$ in the past.

$$W_\Sigma(t;1) = \sum_{i=1}^{N} W(t_i) = \sum_{j=1}^{J} \sum_{i=1}^{N} u_j(t_i) = \sum_{j=1}^{J} U_j(t_0) = W(t_0) \; ; \; W(t;1) = \frac{W_\Sigma(t;1)}{N} \quad \text{(A.15)}$$

The function $W(t;1)$ (A.15) denotes the mean volume of consecutive trades made with the portfolio during $\Delta$. The total value $Q_\Sigma(t;1)$ and the mean value $Q(t;1)$ (A.16) of trades with the portfolio determine the mean price $s(t;1)$ (A.16) per share of the portfolio at time $t$ during $\Delta$, like (A.11):

$$Q(t;1) = \frac{1}{N} \sum_{i=1}^{N} Q(t_i) = \frac{Q_\Sigma(t;1)}{N} \quad ; \; s(t;1) = \frac{1}{W(t_0)} \sum_{i=1}^{N} s(t_i) \, W(t_i) = \frac{Q(t;1)}{W(t;1)} = \frac{Q_\Sigma(t;1)}{W_\Sigma(t;1)} \quad \text{(A.16)}$$

Due to (A.15), one may use the number of shares $W(t_0)$ (A.8) at time $t_0$ instead of the current number of shares $W_\Sigma(t;1)$ (A.15) at time $t$. The time series of values $Q(t_i)$, volumes $W(t_i)$, and prices $s(t_i)$ (A.14) model the trades with the portfolio, like the time series of values $c_j(t_i)$, volumes $u_j(t_i)$, and prices $p_j(t_i)$ (A.12) model the trades with each security $j=1,..J$ of the portfolio in the amounts that are equal to the numbers $U_j(t_0)$ of shares of the portfolio’s securities at time $t_0$ in the past. The total volume $W_\Sigma(t;1)$ (A.15) of shares traded during $\Delta$ exactly equals the total number of shares $W(t_0)$ (A.8) in the portfolio at time $t_0$. That proves that the values $Q(t_i)$, volumes $W(t_i)$, and prices $s(t_i)$ (A.14) model the trade with the portfolio as with a single security. We underline that the investor doesn’t trade shares of his portfolio during $\Delta$ but only models the trade with the portfolio, portfolio return, and variance.

### ***A.2. Market-based equation on random returns of the portfolio***

Let us use the time series of values $Q(t_i)$, volumes $W(t_i)$, and prices $s(t_i)$ (A.14) that model the trades with the portfolio and derive the equation (A.20) that defines the dependence of portfolio random gross returns $R(t_i,t_0)$ (A.17) at time $t_i$ on random gross returns $R_j(t_i,t_0)$ of its securities:

$$R(t_i,t_0) = \frac{s(t_i)}{s(t_0)} \quad ; \quad R(t,t_0) = \frac{s(t;1)}{s(t_0)} \tag{A.17}$$

We emphasize that (A.14; A.17) defines random prices per share $s(t_i)$ and random returns $R(t_i,t_0)$ at time $t_i$ of the portfolio that is traded at the exchange in the same manner as (A.6) defines random prices $p_j(t_i)$ and random returns $R_j(t_i,t_0)$ of security $j$. The establishes the complete equivalence between the description of securities traded at the exchange and portfolios that are composed of these securities.

To obtain the equation (A.20) one should use the dependence of values $Q(t_i)$, volumes $W(t_i)$ (A.12-A.14) on the values $C_j(t_i)$ and volumes $U_j(t_i)$ (A.6) and obtain the dependence of random price $s(t_i)$ (A.14) per share of the portfolio at time $t_i$ on random prices $p_j(t_i)$ of the securities $j=1,2,..J$. The mean gross return $R(t,t_0)$ (A.17) of the portfolio equals the ratio of the current mean price $s(t;1)$ per share of the portfolio during $\Delta$ to the price $s(t_0)$ at time $t_0$ in the past and coincides with the mean return $R(t,t_0)$ (1.6). Let us present the VWAP $s(t;1)$ (A.16) of the portfolio as (A.18):

$$s(t;1) = \frac{Q_\Sigma(t;1)}{W(t_0)} = \frac{1}{W(t_0)} \sum_{j=1}^{J} C_{\Sigma j}(t) \frac{U_j(t_0)}{U_{\Sigma j}(t;1)} = \sum_{j=1}^{J} p_j(t) x_j(t_0) \;\; ; \;\; x_j(t_0) = \frac{U_j(t_0)}{W(t_0)} \tag{A.18}$$

The functions $x_j(t_0)$ (A.18) denote the relative numbers of shares $U_j(t_0)$ of security $j$ in the total number of shares $W(t_0)$ (A.8) in the portfolio. One may use (A.12-A.14; A.17) and obtain:

$$R(t_i,t_0) = \frac{Q(t_i)}{s(t_0)W(t_i)} = \frac{\sum_{j=1}^{J} c_j(t_i)}{s(t_0)W(t_i)} = \frac{\sum_{j=1}^{J} p_j(t_i)\, u_j(t_i)}{s(t_0)W(t_i)} = \sum_{j=1}^{J} \frac{p_j(t_i)}{p_j(t_0)} \frac{p_j(t_0)U_j(t_0)}{s(t_0)W(t_0)} \frac{u_j(t_i)}{W(t_i)} \frac{W(t_0)}{U_j(t_0)} \tag{A.19}$$

One may easily transform (A.19) into the equation on random returns $R(t_i,t_0)$ of the portfolio:

$$R(t_i,t_0) = \sum_{j=1}^{J} R_j(t_i,t_0) \cdot X_j(t_0) \cdot \frac{x_j(t_i)}{x_j(t_0)} \tag{A.20}$$

The equation (A.20) describes the dependence of random returns $R(t_i,t_0)$ of the portfolio on random returns $R_j(t_i,t_0)$ of its securities $j=1,..J$.

$$X_j(t_0) = \frac{p_j(t_0)U_j(t_0)}{s(t_0)W(t_0)} = \frac{C_j(t_0)}{Q(t_0)} \quad ; \quad x_j(t_i) = \frac{u_j(t_i)}{W(t_i)} \tag{A.21}$$

The functions $X_j(t_0)$ (A.20; A.21) describe the relative amounts invested into security $j$ at time $t_0$. The functions $x_j(t_i)$ (A.20; A.21) describe the random relative amounts of the adjusted trade volumes $u_j(t_i)$ with security $j$ in the volume $W(t_i)$ that models the trade with the portfolio at time $t_i$. More simply, $x_j(t_i)$ (A.20; A.21) is the random share of the adjusted trade volume $u_j(t_i)$ with security $j$ in the trade volume $W(t_i)$ with the portfolio at time $t_i$. The random factor $x_j(t_i)/x_j(t_0)$ in the equation (A.20) describes the direct dependence of portfolio random returns $R(t_i,t_0)$ on random trades made with securities at the exchange during $\Delta$. Markowitz didn’t consider the trades at the exchange as the origin of random returns and his equation (A.4) didn’t account this random factor $x_j(t_i)/x_j(t_0)$. One may easily obtain that equation (A.20) defines the same portfolio mean return $R(t,t_0)$ (1.6). At the same time the equation (A.20) results in the portfolio variance $\Theta(t,t_0)$ (A.28) that accounts for the random volumes of the consecutive trades. The decomposition of the variance $\Theta(t,t_0)$ (A.28) by portfolio’s securities differs a lot from Markowitz’s variance $\Theta_M(t,t_0)$ (A.1) (Olkhov, 2025a; 2025b).

One may show (Olkhov, 2025a; 2025b) that if all volumes of consecutive trades are constant $U_j(t_i)=U_j$ during $\Delta$, then $x_j(t_i)=x_j(t_0)$, the relative random trade volumes equal a unit, and the equation (A.20) is reduced to Markowitz’s equation (A.4). Hence, the use of Markowitz’s variance $\Theta_M(t,t_0)$ (A.1), which is the consequence of (A.4), for the description of the variance of portfolio that is traded at the exchange is limited by a case of constant trade volumes with securities.

The use of the values $Q(t_i)$, volumes $W(t_i)$, and prices $s(t_i)$ (A.14), which model the consecutive trades with the portfolio as with a single security, results in the same description of the market-based variance of the portfolio and the market-based variance of any tradable security.

### *A.3. Market-based portfolio variance $\Theta(t,t_0)$*

Let us consider the equation (A.14) on the values $Q(t_i)$, volumes $W(t_i)$, and prices $s(t_i)$ of consecutive trades with the portfolio as with a single security. The market-based mean price $s(t;1)$ (A.16) per share of the portfolio has VWAP form, the same as the mean prices $p_j(t;1)$ (A.11). To derive market-based variance $\Phi(t;1)$ (Olkhov, 2022; 2023a), one should consider the identity (A.22) that determines the dependence of $E_m[s^2(t_i)]$ on the mean price $s(t;1)$:

$$E_m[s^2(t_i)] = E_m[s(t_i) \cdot s(t_i)] = {E_m}^2[s(t_i)] + cov[s(t_i), s(t_i)] \qquad \text{(A.22)}$$

The function $cov[s(t_i),s(t_i)]$ (A.22) denotes the variance $\Phi(t)$ (A.24; A.25) of random prices $s(t_i)$. Let us consider the square (A.23) of equation (A.14) and define the weight function $w(t_i;2)$:

$$Q^2(t_i) = s^2(t_i) \cdot W^2(t_i) \quad ; \quad w(t_i;2) = \frac{W^2(t_i)}{W_\Sigma(t;2)} \quad ; \quad \sum_{i=1}^{N} w(t_i;2) = 1 \tag{A.23}$$

We define the variance $\Phi(t)$ of prices as an average by the weight function $w(t_i;2)$:

$$\Phi(t) = E_m\left[\left(s(t_i) - s(t;1)\right)^2\right] = cov[s(t_i), s(t_i)] = \sum_{i=1}^{N}\left(s(t_i) - s(t;1)\right)^2 w(t_i;2) \tag{A.24}$$

The direct calculations of (A.24) give the variance $\Phi(t)$ in the form:

$$\Phi(t) = \frac{\psi^2(Q) - 2\,\varphi(Q,W) + \chi^2(W)}{1 + \chi^2(W)} \cdot s^2(t;1) \tag{A.25}$$

The functions in (A.25) denote the coefficient of variation $\psi(Q)$ of values $Q(t_i)$, coefficient of variation $\chi(W)$ of volumes $W(t_i)$, and their covariance $\varphi(Q,W)$ (A.26), normalized to their mean values $Q(t;1)$ (A.16) and volumes $W(t;1)$ (A.15):

$$\psi^2(Q) = \frac{cov[Q(t_i),Q(t_i)]}{Q^2(t;1)} \quad ; \quad \chi^2(W) = \frac{cov[W(t_i),W(t_i)]}{W^2(t;1)} \quad ; \quad \varphi(Q,W) = \frac{cov[Q(t_i),W(t_i)]}{Q(t;1)W(t;1)} \tag{A.26}$$

The random returns $R(t_i,t_0)$ and the mean return $R(t,t_0)$ (A.17) of the portfolio and the variance $\Phi(t)$ (A.25) of prices of the portfolio determine the variance $\Theta(t,t_0)$ (A.27; A.28) of the portfolio returns with respect to its price $s(t_0)$ per share at time $t_0$ in the past:

$$\Theta(t,t_0) = E_m\left[\left(R(t_i,t_0) - R(t,t_0)\right)^2\right] \tag{A.27}$$

$$\Theta(t,t_0) = \frac{\Phi(t)}{s^2(t_0)} = \frac{\psi^2(Q) - 2\,\varphi(Q,W) + \chi^2(W)}{1 + \chi^2(W)} \cdot R^2(t,t_0) \tag{A.28}$$

One may consider the coefficient of variation $\chi(W)$ as a measure of randomness of the time series of volumes $W(t_i)$ of consecutive trades with the portfolio. If one assumes that all volumes of the consecutive trades during $\Delta$ with all $j=1,..J$ securities of the portfolio are constant $U_j(t_i)=U_j$, hence the trade volumes $W(t_i)=W$ are constant. Then the coefficient of variation $\chi(W)=0$ and the covariance $\varphi(Q,W)=0$, and the variance $\Theta(t,t_0)$ (A.28) coincides with the expression of Markowitz’s variance $\Theta_M(t,t_0)$ (A.1).

If the coefficient of variation $\chi(W)$ is small, then one may approximate the variance by the Taylor series by the coefficient of variation $\chi(W)$ near $\chi(W)=0$, taking Markowitz’s variance $\Theta_M(t,t_0)$ (A.1) as a zero approximation (Olkhov, 2025b). If $\chi(W)$ is large, one should account for the impact of the coefficient of variation $\chi(W)$ and consider the market-based variance $\Theta(t,t_0)$ (A.28).

The market-based variance of any single security has the same expression as the portfolio variance $\Theta(t,t_0)$ (A.28) but the coefficients of variation of the time series of values $Q(t_i)$ and volumes $W(t_i)$ (A.14) with the portfolio should be substituted by the coefficients of variation of time series of values $C_j(t_i)$ and volumes $U_j(t_i)$ (A.6) of consecutive trades with security $j$. The expression that describes the decomposition of the portfolio variance $\Theta(t,t_0)$ by its $j=1,..J$ securities is given in Olkhov (2025a; 2025b).

## Appendix B. Risk measure of future variance deviations

Markowitz (1952) proposed the forecasts of the variance $\Theta_M(T,t_0)$ at horizon $T$ as a measure of risks that at horizon $T$ random returns may deviate from their forecast. However, at horizon $T$ the future variance may deviate from its current forecast $\Theta(T,t_0)$, just like future returns may deviate from their predictions. We measure these risks by the forecast of variance-of-variance. We recall that Samuelson (1970) described the importance of all high statistical moments for the portfolio analysis, and variance-of-variance is only one of such high statistical moments. The variance-of-variance, or volatility-of-volatility, has been studied at least since Whaley (1993), Ingber and Wilson (1999), Engle and Ishida (2002), and Whaley (2009) in stochastic volatility models of option pricing. Our model differs from stochastic volatility models in option pricing but is, in some sense, based on Samuelson’s (1970) results.

We denote $E_m[…]$ (B.2) as the forecast of mathematical expectation at horizon $T$, which averages the predicted time series of values and volumes of trades during the future interval $\Delta_T$ (B.1):

$$\Delta_T = \left[T - \frac{\Delta}{2};\ T + \frac{\Delta}{2}\right] \quad ; \quad t_i \in \Delta \quad ; \ i = 1, \ldots N \tag{B.1}$$

One may present the forecasts of the mean return $R(T,t_0)$ and variance $\Theta(T,t_0)$ during $\Delta_T$ (B.1):

$$R(T,t_0) = E_m[R(t_i,t_0)] \quad ; \quad \Theta(T,t_0) = E_m\left[\left(R(t_i,t_0) - R(T,t_0)\right)^2\right] \tag{B.2}$$

Let us introduce a random variable $Y(t_i,t_0)$ (B.3) that describes the random square of the deviations of future returns $R(t_i,t_0)$ from the predicted return $R(T,t_0)$ (B.2) during $\Delta_T$ (B.1):

$$\mathrm{Y}(t_i,t_0) = \left(R(t_i,t_0) - R(T,t_0)\right)^2 \quad ; \quad \mathrm{Y}(T,t_0) = \Xi_m[\mathrm{Y}(t_i,t_0)] \tag{B.3}$$

The probability distribution of the random variable $Y(t_i,t_0)$ (B.3) during $\Delta_T$ (B.1) is different from the probability of random returns $R(t_i,t_0)$. To highlight that, we denote $\Xi_m[…]$ as the mathematical expectation of random variable $Y(t_i,t_0)$ (B.3) during $\Delta_T$ (B.1). As we show below, the mean value $Y(T,t_0)=\Xi_m[Y(t_i,t_0)]$ of random $Y(t_i,t_0)$ (B.3) equals the predicted variance $\Theta(T,t_0)$ (B.2).

We consider the predictions of variance $\Omega(T,t_0)$ (B.4) as a measure of risks that random variable $Y(t_i,t_0)$ (B.3) during future averaging interval $\Delta_T$ (B.1) may deviate from the forecast of its mean value $Y(T,t_0)$, which equals the variance $\Theta(T,t_0)$ (B.2).

$$\Omega(T,t_0) = \Xi_m\left[\left(Y(t_i,t_0) - Y(T,t_0)\right)^2\right] \tag{B.4}$$

To show that the forecast of the mean value $Y(T,t_0)$ (B.3) during $\Delta_T$ (B.1) equals the variance $\Theta(T,t_0)$ (B.2), let us consider a random variable $Z(t_i)$ (B.5; B.6):

$$\mathrm{Y}(t_i,t_0) = \left(R(t_i,t_0) - R_t(T,t_0)\right)^2 = \frac{\left(s(t_i)-s(T;1)\right)^2}{s^2(t_0)} = \frac{1}{s^2(t_0)}\mathrm{Z}(t_i) \tag{B.5}$$

$$\mathrm{Z}(t_i) = \left(s(t_i) - s(T;1)\right)^2 \tag{B.6}$$

The variable $Z(t_i)$ (B.6) describes the random squares of deviations of portfolio prices $s(t_i)$ (A.14) from the “expected” mean price $s(T;1)$ (A.16; A.18) during $\Delta_T$ (B.1). It is obvious that

$$\mathrm{Y}(T,t_0) = \Xi_m[\mathrm{Y}(t_i,t_0)] = \frac{1}{s^2(t_0)}\Xi_m[\mathrm{Z}(t_i)] = \frac{1}{s^2(t_0)}\mathrm{Z}(T) \tag{B.7}$$

Let us introduce the equation on the random variable $Z(t_i)$ that is like the equation on the random price $s(t_i)$ (A.14) of the portfolio. We define a random variable $z(t_i)$ (B.8) that obeys (B.9):

$$\mathrm{z}(t_i) = s(t_i) - s(T;1) \quad ; \quad Z(t_i) = \mathrm{z}^2(t_i) \tag{B.8}$$

From (A.14; A.16; B.8), obtain:

$$z(t_i) \cdot W(t_i) = s(t_i)W(t_i) - s(T;1)W(t_i) = Q(t_i) - s(T;1)W(t_i) = d(t_i) \tag{B.9}$$

The equation (B.9) is like (A.14), but the value $Q(t_i)$ is substituted by the value $d(t_i)$. The square of (B.9) takes the form of the equation (B.10) on the random variable $Z(t_i)$:

$$d^2(t_i) = [s(t_i) - s(T;1)]^2 W^2(t_i) = Z(t_i) \cdot W^2(t_i) \tag{B.10}$$

A simple change of variables (B.11) presents the equation (B.10) as (B.12), which has completely the same form as the equation (A.14):

$$D(t_i) = d^2(t_i) \quad ; \quad H(t_i) = W^2(t_i) \tag{B.11}$$

$$D(t_i) = Z(t_i) \cdot H(t_i) \tag{B.12}$$

From (B.12), obtain the mean $Z(T)$ (B.13) in the form of VWAP $s(t;1)$ (A.16; A.18):

$$Z(T) = \frac{1}{H_\Sigma(T;1)}\sum_{i=1}^{N} Z(t_i) \cdot H(t_i) = \frac{D(T;1)}{H(T;1)} = \frac{D_\Sigma(T;1)}{H_\Sigma(T;1)} \tag{B.13}$$

We define the statistical moments $D(T;n)$ (B.14) and $H(T;n)$ (B.15) alike to (A.9; A.10; A.29):

$$D(T;n) = E[D^n(t_i)] = \frac{1}{N}\sum_{i=1}^{N} D^n(t_i) \quad ; \quad D_\Sigma(T;n) = \sum_{i=1}^{N} D^n(t_i) \tag{B.14}$$

$$H(T;n) = E[H^n(t_i)] = \frac{1}{N}\sum_{i=1}^{N} H^n(t_i) \quad ; \quad H_\Sigma(T;n) = \sum_{i=1}^{N} H^n(t_i) \tag{B.15}$$

We highlight that $Z(T)$ (B.13) is the “expected” mean at horizon $T$ during the interval $\Delta_T$ (B.1). If one expresses the mean $Z(T)$ (B.13) via (B.6), then, like from (A.22- A.24) and (A.25), one obtains that the mean $Z(T)$ equals the variance $\Phi(T)$ of portfolio prices at horizon $T$ during $\Delta_T$ (B.1):

$$Z(T) = \sum_{i=1}^{N}\left(s(t_i) - s(T;1)\right)^2 \cdot w(t_i;2) = \Phi(T) \tag{B.16}$$

Hence, from (B.5; B.16), one obtains that the mean value $Y(T,t_0)$ (B.3; B.7) during $\Delta_T$ (B.1) equals (B.17) the variance $\Theta(T,t_0)$ (B.2; A.28)

$$\mathrm{Y}(T,t_0) = \Xi_m[\mathrm{Y}(t_i,t_0)] = \frac{1}{s^2(t_0)}\mathrm{Z}(T) = \frac{\Phi(T)}{s^2(t_0)} = \Theta(T,t_0) \tag{B.17}$$

To calculate the variance $\Omega(T,t_0)$ (B.4) of variable $Y(t_i,t_0)$ we derive the variance $V(T)$ (B.19) of variable $Z(t_i)$. We follow (A.22-A.25) and, similar to the derivation of the variance $\Phi(T)$ (A.24; A.25) of prices, we consider the square (B.18) of the equation (B.12) on the random variable $Z(t_i)$:

$$D^2(t_i) = Z^2(t_i) \cdot H^2(t_i) \tag{B.18}$$

From (A.22-A.24) and from (B.4; B.17), obtain the variance $V(T)$ (B.19) of variable $Z(t_i)$ (B.6):

$$\mathrm{V}(T) = \Xi_m\left[\left(\mathrm{Z}(t_i) - Z(T)\right)^2\right] = \sum_{i=1}^{N}\left(\mathrm{Z}(t_i) - Z(T)\right)^2 \frac{H^2(t_i)}{H_\Sigma(T;2)} \tag{B.19}$$

The equation (B.18) has the same form as (A.23), and we derive the variance $V(T)$ (B.20) of variable $Z(t_i)$ in the same form as the variance $\Phi(T)$ (A.25):

$$V(T) = \frac{\psi^2(D) - 2\,\varphi(D,H) + \chi^2(H)}{1+\chi^2(H)} \cdot Z^2(T) = \frac{\psi^2(D) - 2\,\varphi(D,H) + \chi^2(H)}{1+\chi^2(H)} \cdot \Phi^2(T) \tag{B.20}$$

The coefficients of variations $\psi(D)$ and $\chi(H)$ and the covariance $\varphi(D,H)$ in (B.20) are determined like (A.26), but the values $Q(t_i)$ in (A.26) are substituted by the values $D(t_i)$ (B.11) and the volumes $W(t_i)$ are substituted by the volumes $H(t_i)$ (B.11):

$$\psi^2(D) = \frac{cov[D(t_i),D(t_i)]}{D^2(T;1)} \quad ; \quad \chi^2(H) = \frac{cov[H(t_i),H(t_i)]}{H^2(T;1)} \quad ; \quad \varphi(D,H) = \frac{cov[D(t_i),H(t_i)]}{D(T;1)H(T;1)} \tag{B.21}$$

From (B.4-B.7), obtain the variance $\Omega(T,t_0)$ (B.4; B.22) of variable $Y(t_i,t_0)$ (B.5):

$$\Omega(T,t_0) = \frac{V(T)}{s^4(t_0)} = \frac{\psi^2(D) - 2\,\varphi(D,H) + \chi^2(H)}{1+\chi^2(H)} \cdot \frac{\Phi^2(T)}{s^4(t_0)} = \frac{\psi^2(D) - 2\,\varphi(D,H) + \chi^2(H)}{1+\chi^2(H)} \cdot Y^2(T,t_0) \tag{B.22}$$

The “expected” variance $\Omega(T,t_0)$ (B.22) is the forecast of the variance of variance of portfolio returns and is a measure of $2^{nd}$-order risks that at horizon $T$ the future variance may deviate from its current forecast.

One may derive the coefficients of variations $\psi(D)$, $\chi(H)$, and the covariance $\varphi(D,H)$ (B.21) through the statistical moments of values $Q(t_i)$ and volumes $W(t_i)$ oneself. We omit here these simple, but long exercises.